\documentclass[11pt,letterpaper]{article}
\usepackage[hmargin=1.05in,vmargin=1in]{geometry}
\usepackage{amsmath,amssymb,amsthm,booktabs,url}
\usepackage[hidelinks]{hyperref}
\newcommand{\doiLink}[1]{\href{https://doi.org/#1}{\mbox{doi:\nolinkurl{#1}}}}
\newcommand{\arxivLink}[1]{\href{https://arxiv.org/abs/#1}{\mbox{arXiv:\nolinkurl{#1}}}}
\newcounter{algorithm}
\newcounter{claim}
\newtheorem{theorem}{Theorem}
\newtheorem{lemma}{Lemma}
\newtheorem{proposition}{Proposition}
\theoremstyle{definition}
\newtheorem{definition}{Definition}
\newcommand{\fixedbundle}[1]{\fbox{\ensuremath{#1}}}

\newcommand{\fairnotion}[1]{#1}
\newcommand{\efx}{\fairnotion{EFX}}
\newcommand{\eefx}{\fairnotion{EEFX}}
\newcommand{\reefx}{\fairnotion{REEFX}}
\newcommand{\efone}{\fairnotion{EF1}}
\newcommand{\efl}{\fairnotion{EFL}}

\begin{document}
\begin{center}
{\LARGE\bfseries\rule{0pt}{13.69pt}Reverse Epistemic \efx{} Allocations Exist\\
for Monotone Valuations\par}
\vspace{21pt}
\small
\begin{tabular}{c@{\hspace{3em}}c}
\large Amirmahdi Karami & \large Masoud Seddighin\\[2pt]
Amirkabir University of Technology & Tehran Institute for Advanced Studies,\\
 & Khatam University, Tehran, Iran
\end{tabular}
\end{center}\vspace{-9pt}
\begin{abstract}

We study the problem of allocating a set of indivisible goods among $n$ agents with monotone
valuation functions. In an epistemic \efx{} (\eefx{}) allocation, for every agent $i$, it is possible
to redistribute the goods allocated to the other agents such that $i$ does not strongly envy any
of them. Caragiannis et al. introduced this notion for indivisible items, and Akrami and Rathi
showed that an \eefx{} allocation always exists for monotone valuations.

In this paper, we introduce \textit{reverse epistemic \efx{}} (\reefx{}). In a \reefx{} allocation,
for every agent $i$, it is possible to redistribute the goods allocated to the other agents such
that none of them strongly envies $i$. We show that for any number of agents with monotone
valuations, there always exists a \reefx{} allocation of all the goods.
\end{abstract}

\section{Introduction}
In the discrete fair division problem, we are given a set of indivisible goods and a set of
agents who may value these goods differently. The goal is to partition the goods into bundles,
one for each agent, in a way that is fair to all agents.
Over the past two decades, researchers have studied this problem extensively~\cite{ref6,ref7,ref10,ref11}. A central challenge throughout this line of work has been to
identify notions of fairness that are both meaningful to the agents and achievable in every
instance. To this end, researchers have proposed a variety of fairness notions and studied
in depth the conditions under which each can be guaranteed~\cite{ref4,ref6,ref7,ref8,ref11}.

A natural way to assess the fairness of an allocation is to ask each agent whether she prefers
another agent's bundle to her own. An allocation is called \textit{envy-free} if no agent does.
Envy-freeness is a central notion in fair division and has been studied extensively in the
context of \textit{cake cutting}, where the goal is to divide a continuously divisible resource
among agents~\cite{azizMackenzie2016}. With indivisible goods, however, even a single good
can make envy-freeness impossible. If two agents both value the good positively, whichever
agent does not receive it envies the other.

Two well-known relaxations of envy-freeness for indivisible goods are envy-freeness up to one
good (\efone{}) and envy-freeness up to any good (\efx{}) \cite{ref7,ref10,ref11}. In an \efone{} allocation, if agent
$i$ envies agent $j$, there exists a good in the bundle of $j$ whose removal eliminates the envy of $i$
towards $j$. In an \efx{} allocation, the same property should hold for the removal of \textit{any} good in
the bundle of $j$. We say that $i$ \textit{strongly envies} $j$ if her envy persists after the removal of at least
one such good.

While an \efone{} allocation can be found in polynomial time \cite{ref10}, the existence of \efx{} allocations
remained open for almost a decade. Recently, Akrami et al. \cite{ref3} showed that even for three agents
with submodular valuations and eight goods, an \efx{} allocation may not exist. This makes
it particularly interesting to understand which of the guarantees provided by \efx{} can always
be achieved. For instance, a complete \efx{} allocation always exists for three agents with
additive valuations~\cite{chaudhuryThree}. More generally, one can approximate the \efx{}
inequalities~\cite{ref11} or satisfy all these inequalities by leaving a small number of
goods unallocated~\cite{ref8}.

Consider an \efx{} allocation and fix an arbitrary agent $i$. The allocation provides two guarantees for agent $i$. First, agent $i$ does not strongly envy any of the other agents. Second, none of
the other agents strongly envies agent $i$. Clearly, if the first guarantee holds for all the agents, so
does the second one, and vice versa.

Suppose now that agent $i$ knows only which goods she receives. From her perspective,
the remaining goods could be distributed among the other agents in many different ways.
The notion of \textit{epistemic \efx{}} (\eefx{}), introduced by Caragiannis et al.~\cite{ref6},
requires that for every agent $i$, at least one such distribution leaves $i$ without
strong envy toward any other agent. The distribution may be different for each agent.
Akrami and Rathi~\cite{ref4} showed that an \eefx{} allocation always exists for agents
with monotone valuations.

We can apply the same reasoning to the second guarantee of \efx{} by reversing the direction
of envy. Fix the bundle allocated to agent $i$. In \eefx{}, it is $i$ who compares her bundle
with those of the other agents, using her own valuation. In the reverse direction, each
other agent compares her bundle with $i$'s, using her own valuation. We therefore seek
a single redistribution of the remaining goods under which none of these agents strongly
envies $i$. This motivates the following question.
\begin{quote}
\textit{Can we allocate all the goods such that, for every agent} $i$\textit{, the goods allocated to the}
\textit{remaining agents can be redistributed among them in a way that none of them strongly}
\textit{envies} $i$\textit{?}
\end{quote}

\subsection{Our Results and Techniques}
We call an allocation satisfying the above property a \textit{reverse epistemic \efx{}} (\reefx{}) allocation.
To describe both notions, fix agent $i$'s bundle and redistribute the remaining goods
among the other agents. We call the resulting allocation a \textit{forward certificate}
(\eefx{} certificate) for $i$ if $i$ does not strongly envy any other agent, and a
\textit{reverse certificate} (\reefx{} certificate) for $i$ if no other agent strongly envies
$i$. A certificate describes a possible allocation consistent with what $i$ knows and
need not coincide with the actual allocation.

Our main result is the following theorem.

\begin{theorem}\label{thm:existence} For any number of agents with monotone valuation functions, there exists a complete
\reefx{} allocation.
\end{theorem}

To see the main difference between \eefx{} and \reefx{}, suppose that we would like to partition
the goods into $n$ bundles such that any of these bundles can be allocated to agent $i$. For \eefx{}, it
suffices to find an \efx{} allocation for $n$ identical copies of agent $i$, as in the algorithm of Akrami
and Rathi \cite{ref4}. Indeed, irrespective of which bundle we allocate to $i$, the remaining $n - 1$ bundles
provide an \eefx{} certificate for her. For \reefx{}, the valuation function of $i$ does not even appear
in the inequalities that we need to satisfy.

Consider the instance given in Table~\ref{tab:eefx-not-reefx}. The allocation in the last column is \efx{} for four
identical copies of agent 1. However, if we fix the bundle of agent 1 and remove $z$ from her bundle
for the purpose of comparison, each of the other three agents needs a bundle of value at least
four. We can satisfy any two of these agents simultaneously by allocating $a$ and $b$ to them in an
appropriate order. On the other hand, at least one of the three agents receives neither $a$ nor $b$
and hence receives a bundle of value at most one.

\begin{table}[ht]\centering
\begin{tabular}{ccccccc}
\toprule
Agent & $h$ & $z$ & $a$ & $b$ & $c$ & Allocated bundle \\
\midrule
1 & 4 & 1 & 4 & 4 & 4 & $\{h, z\}$ \\
2 & 4 & 1 & 4 & 4 & 1 & $\{a\}$ \\
3 & 4 & 1 & 4 & 4 & 1 & $\{b\}$ \\
4 & 4 & 1 & 4 & 1 & 1 & $\{c\}$ \\
\bottomrule
\end{tabular}
\caption{An \eefx{} allocation that is not \reefx{}. The valuation functions are additive.}
\label{tab:eefx-not-reefx}
\end{table}

In fact, the allocation in Table~\ref{tab:eefx-not-reefx} is \eefx{} for the original instance as well. Agents 1, 2, and
3 do not strongly envy any other agent, and for agent 4 we can partition the remaining goods
into $\{h\}$, $\{a\}$, and $\{z, b\}$. Note that this instance also admits an \efx{} allocation. It suffices to
allocate $\{h\}$, $\{a\}$, $\{b\}$, and $\{z, c\}$ to agents 1 through 4, respectively.

\paragraph{Allocating the last bundle.} We say that a bundle is \textit{\reefx{}-feasible} for agent $i$
if there exists a \reefx{} certificate for $i$ when she receives this bundle. Suppose for the moment
that we can partition the goods into $n$ \reefx{}-feasible bundles for $i$. Even if we allocate one of
these bundles to $i$, we cannot simply remove agent $i$ and her bundle from the instance and recurse
on the remaining agents. To see the difficulty, consider the last agent $r$ in this procedure. We
have no choice but to allocate all the remaining goods to $r$. However, all the $n - 1$ agents that
we have removed from the instance should receive bundles in the certificate for $r$.

Our main observation is that we can use the bundles allocated in the previous steps to construct
this certificate. More precisely, we show that if none of the $n - 1$ allocated bundles is \reefx{}-feasible for $r$, then the remaining goods form a \reefx{}-feasible bundle for $r$. In fact, we prove
the following more general statement in Lemma~\ref{lem:partition}.
\begin{quote}
\textit{If} $p < n$ \textit{pairwise disjoint bundles are \reefx{}-infeasible for an agent} $r$\textit{, the remaining}
\textit{goods can be partitioned into} $n - p$ \textit{\reefx{}-feasible bundles for} $r$\textit{.}
\end{quote}
Note that by setting $p = 0$ we obtain the partition that we assumed to exist at the beginning of
the discussion.

We briefly explain the proof for $p = n-1$. We ask each agent other than $r$, in an arbitrary order,
to choose her most valuable bundle among the previously allocated bundles and the \reefx{}-feasible subsets for $r$ of the remaining goods. Once a bundle is chosen, we remove its goods from
further consideration. These choices are only used to construct a certificate and do not change
the allocation.

Suppose that one of the previously allocated bundles is never chosen. Every agent other than
$r$ could have chosen this bundle and hence values her choice at least as much. Thus, by giving
the unchosen bundle to $r$ and the chosen bundles to the respective agents, we obtain a certificate
for the unchosen bundle. This contradicts our assumption that none of the previously
allocated bundles is \reefx{}-feasible for $r$. It follows that the $n - 1$ choices form a permutation of
the $n - 1$ previously allocated bundles.

Let us see why this permutation certifies the bundle of $r$. Suppose, for a contradiction,
that her bundle is not \reefx{}-feasible for $r$, and let $C$ be an inclusion-wise minimal
\reefx{}-infeasible subset of her bundle. For every $g \in C$, the bundle $C \setminus \{g\}$
was available to every other agent at the time of her choice. Thus, each of these agents
values her choice at least as much as $C \setminus \{g\}$ for \emph{every} $g \in C$.
This gives a certificate for $C$, which contradicts the choice of $C$.

It remains to ensure that every bundle we allocate is \reefx{}-infeasible for all the agents who
remain unassigned. To this end, we use the matching argument of Akrami and Rathi \cite{ref4}. In each
step, we allocate a subset of the bundles in our partition to precisely the unassigned agents for
whom at least one of these bundles is \reefx{}-feasible. This enables us to apply Lemma~\ref{lem:partition} in the
next step.

\paragraph{\eefx{} and \reefx{}.} In Section~\ref{sec:certificates}, we study the relation between the two notions. In particular,
suppose that for each agent we require the \textit{same} redistribution to certify both guarantees. We
show that even this requirement can be satisfied in an instance that admits no \efx{} allocation.
Moreover, on the very same instance, we give an allocation that is both \eefx{} and \reefx{} but
for which the two certificates of one agent have to be different.

\subsection{Further Related Work}
The extent to which an agent envies other agents depends on the information available to
her about the allocation. Aziz et al.~\cite{ref5} study this observation and introduce the notion
of epistemic envy-freeness. They also consider settings in which each agent knows the bundles
allocated to a subset of the other agents, determined by a social network. Hosseini et
al.~\cite{hosseiniWithholding} study a related question and investigate how many goods need to be
hidden from the agents to eliminate envy.

Caragiannis et al.~\cite{ref6} extend the epistemic approach to \efx{} and give a polynomial-time
algorithm for computing \eefx{} allocations for additive valuations. Akrami and Rathi~\cite{ref4}
establish the existence of \eefx{} allocations for monotone valuations. More recently, Feldman
et al.~\cite{feldmanEPMMS} introduce the notion of epistemic pairwise maximin share
(\fairnotion{EPMMS}) and show that an \fairnotion{EPMMS} allocation always exists for three
agents with additive valuations. Cohen et al.~\cite{cohenEPMMS} extend this result to four
agents. A common feature of these notions is that the fairness of a bundle for an agent can
be determined using only her own valuation function. For \reefx{}, on the other hand, the
feasibility of a bundle for an agent depends entirely on the valuation functions of the
other agents.

Another line of work studies the extent to which the guarantees of \efx{} can be achieved
when some goods are left unallocated. Chaudhury et al.~\cite{ref8} show that one can obtain
an \efx{} allocation by leaving at most $n-1$ goods unallocated such that no agent envies
the set of unallocated goods. Mahara~\cite{maharaEFX} improves this bound to $n-2$.
Recently, Cui et al.~\cite{cuiThreshold} show that a complete \efx{} allocation always exists
for monotone valuations when the number of goods is at most $n+4$. Together with the
counterexamples of Akrami et al.~\cite{ref3}, this determines the exact threshold on the
number of goods for the existence of \efx{} allocations for $n\geq 3$. Both \eefx{} and
\reefx{} allow us to allocate all the goods without imposing any restriction on their number.

Our proof is also related to the lone-divider approach used in fair division~\cite{ref1,hosseiniOrdinal}.
In this approach, an agent partitions the remaining goods into bundles that are acceptable
to her, and a subset of these bundles is allocated using an envy-free matching. Akrami and
Rathi~\cite{ref4} use a similar approach to establish the existence of \eefx{} allocations.
More recently, Akrami et al.~\cite{ref2} introduce the notion of residual maximin share to
capture the property that allows an agent to partition the remaining goods after some
bundles have been allocated. They also show that \eefx{} and envy-freeness up to one
less-preferred good (\efl{}) can be guaranteed simultaneously for additive valuations.
In our setting, the main difficulty is to partition the remaining goods into bundles for
which the other agents, including those who have already received a bundle, can
simultaneously be satisfied in the corresponding reverse certificates.

\section{Preliminaries}
Let $N = \{1, 2, \ldots , n\}$ be a set of $n \ge 1$ agents and $M$ be a set of $m$ indivisible goods. Each agent $i$
has a valuation function $v_i:2^M\to\mathbb{R}_{\ge 0}$ that assigns a nonnegative value to every subset of goods.
We assume that $v_i(\emptyset ) = 0$ and that the valuation functions are monotone, i.e., for every two sets
$S \subseteq T \subseteq M$, we have $v_i(S) \le v_i(T)$. A valuation function $v_i$ is additive if $v_i(S)=\sum_{g\in S} v_i(\{g\})$
for every $S \subseteq M$.

An allocation $X = \langle X_1, \ldots , X_n\rangle$ is a partition of $M$ into $n$ bundles, where $X_i$ denotes the
bundle allocated to agent $i$. Throughout the paper, we allow empty bundles. In particular, two
different parts of a partition may both be empty.

For ease of notation, for every agent $i$ and every nonempty bundle $B$, we define
\[
d_i(B)=\max_{g\in B}v_i(B\setminus\{g\}),\qquad d_i(\emptyset)=0.
\]
We consider all goods in $B$, including those with zero marginal value. Agent $i$ strongly envies
agent $j$ in $X$ if $v_i(X_i) < d_i(X_j)$. An allocation is \efx{} if no agent strongly envies any other agent.

\begin{definition}[{Epistemic \efx{} \cite{ref4,ref6}}] An allocation $X$ is \eefx{} if for every agent $r \in N$, there
exists an allocation $F^r$ of $M$ such that
\[
F_r^r=X_r \qquad\text{and}\qquad v_r(X_r)\ge d_r(F_i^r)\qquad\text{for every } i\in N\setminus\{r\}.
\]
We call $F^r$ a forward certificate for agent $r$.
\end{definition}

\begin{definition}[{Reverse epistemic \efx{}}] An allocation $X$ is \reefx{} if for every agent $r \in N$,
there exists an allocation $Y^r$ of $M$ such that
\begin{equation}\label{eq:reefx}
Y_r^r=X_r \qquad\text{and}\qquad v_i(Y_i^r)\ge d_i(X_r)\qquad\text{for every } i\in N\setminus\{r\}.
\end{equation}
We call $Y^r$ a reverse certificate for agent $r$.
\end{definition}

Note that for a fixed agent $r$, all the inequalities in~\eqref{eq:reefx} should hold in a single allocation $Y^r$.
However, two agents other than $r$ may strongly envy each other in $Y^r$. Clearly, if $X$ is \efx{}, we
can set $F^r = Y^r = X$ for every $r \in N$.

\section{Existence of \reefx{} Allocations}
In this section, we prove Theorem~\ref{thm:existence}. For $n = 1$, the theorem immediately follows by allocating
all the goods to the only agent. Hence, throughout this section, we assume that $n \ge$ 2.

For every agent $r$, let $\mathcal{D}_r$ denote the family of \reefx{}-feasible bundles for $r$. In other words,
$B \in \mathcal{D}_r$ if and only if there exists an allocation $Y$ of $M$ such that $Y_r = B$ and $v_i(Y_i) \ge d_i(B)$ for
every $i \ne r$. Note that $\mathcal{D}_r$ is defined with respect to the \textit{original} instance and does not change
throughout the algorithm. In particular, $\emptyset$ and every singleton belong to $\mathcal{D}_r$.

We frequently use the following simple observation. In order to show that $B \in \mathcal{D}_r$, it suffices
to find pairwise disjoint sets $Z_i \subseteq M \setminus B$, one for each $i \ne r$, such that $v_i(Z_i) \ge d_i(B)$. Indeed,
we can allocate $B$ to $r$ and $Z_i$ to each agent $i \ne r$. By monotonicity, allocating the leftover goods
to an arbitrary agent other than $r$ preserves all the inequalities.

\subsection{Partitioning the Unallocated Goods}
Suppose that we have already allocated $p$ bundles and would like to partition the unallocated
goods into $n - p$ bundles. The following lemma is the main ingredient of our proof.

\begin{lemma}\label{lem:partition} Let $r \in N$ and let $P_1, \ldots , P_p$ be pairwise disjoint subsets of $M$, where $0\le p < n$. If
$P_j \notin \mathcal{D}_r$ for every $1\le j \le p$, then there exists a partition of $M\setminus\bigcup_{j=1}^p P_j$ into $n - p$ bundles, each
of which belongs to $\mathcal{D}_r$.
\end{lemma}

Before proving Lemma~\ref{lem:partition}, we illustrate the procedure on a simple example. Consider three
agents and five goods $h, z, a, b, c$. The valuations are additive. The value of $h$ to agents 1, 2,
and 3 is four, one, and two, respectively, and the value of every other good to each agent is one.
Suppose that we have allocated $P_1 = \{h, z\}$ to agent 1. Note that $P_1 \in \mathcal{D}_1$, since we can give
one of the three remaining goods to agent 2 and the other two to agent 3. On the other hand,
$P_1 \notin \mathcal{D}_2 \cup \mathcal{D}_3$, since agent 1 values the remaining goods at three, whereas $d_1(P_1) = 4$.

We would like to partition $\{a, b, c\}$ into two bundles in $\mathcal{D}_2$. Observe that $\{a, b, c\} \notin \mathcal{D}_2$, since
each of agents 1 and 3 would need a bundle of value at least two and only one of them could
receive $h$. However, any pair of these goods belongs to $\mathcal{D}_2$. Now let agent 3 choose first. She
prefers $P_1$ to any of these pairs. Agent 1 can then choose $\{a, b\}$, leaving $\{c\}$ for agent 2. The
following table shows the distinction between the allocation and the choices made in the course
of the proof.

\begin{center}
\vspace{-4pt}\begin{tabular}{lccc}
\toprule
 & Agent 1 & Agent 2 & Agent 3 \\
\midrule
Partial allocation & $\{h, z\}$ & unassigned & unassigned \\
Certificate for $\{c\}$ for agent 2 & $\{a, b\}$ & $\{c\}$ & $\{h, z\}$ \\
\bottomrule
\end{tabular}\vspace{-4pt}
\end{center}
The two parts of the desired partition are $\{a, b\}$ and $\{c\}$. In the actual allocation, $\{h, z\}$ remains
with agent 1.

\begin{center}\vspace{-4pt}\begin{minipage}{\linewidth}\small
\hrule\vspace{4pt}
\textbf{\refstepcounter{algorithm}\label{alg:partition}Algorithm~\thealgorithm.} Partitioning the unallocated goods for agent $r$\par\vspace{2pt}\hrule\vspace{1.8em}
\noindent \textbf{Input:} $r$,$\mathcal{D}_r$, and $P_1, \ldots , P_p$ as in Lemma~\ref{lem:partition}.\par
\noindent $R\gets M\setminus\bigcup_{j=1}^p P_j$, \quad $J\gets\{1,\ldots,p\}$, \quad $L\gets\langle\,\rangle$.\par
\noindent \textbf{for} each agent $i \in N \setminus \{r\}$ in an arbitrary order \textbf{do}\par
\noindent \hspace*{1.4em}$\mathcal{B} \gets \{P_j: j \in J\} \cup \{B \subseteq R: B \in \mathcal{D}_r\}$.\par
\noindent \hspace*{1.4em}Choose $Z_i\in\arg\max_{B\in\mathcal{B}}v_i(B)$, breaking ties arbitrarily.\par
\noindent \hspace*{1.4em}\textbf{if} $Z_i = P_j$ for some $j \in J$ \textbf{then} $J \gets J \setminus \{j\}$.\par
\noindent \hspace*{1.4em}\textbf{else} append $Z_i$ to $L$ and set $R \gets R \setminus Z_i$.\par
\noindent Append $R$ to $L$, even if $R = \emptyset$.\par
\noindent \textbf{return} $L$.\par
\vspace{1.1em}\hrule
\end{minipage}\end{center}

\begin{proof}[Proof of Lemma~\ref{lem:partition}] Consider Algorithm~\ref{alg:partition}. Since $\emptyset \in \mathcal{D}_r$, each agent has at least one available
bundle at the time of her choice. Moreover, the bundles $Z_i$ are pairwise disjoint, as the algorithm
removes the goods in each chosen bundle from all subsequent choices. Let $R$ denote the set of
goods remaining at the end of the loop. We prove the following two claims.

\par\addvspace{7pt}
\begin{samepage}
\noindent\textbf{\refstepcounter{claim}\label{clm:chosen}Claim~\theclaim.} \textit{Every bundle} $P_j$ \textit{is chosen by some agent.}\par\nobreak
\vspace{3pt}
\noindent\textit{Proof of Claim~\ref{clm:chosen}.} Suppose otherwise and let $P_j$ be a bundle that is never chosen. Since $P_j$ was available to every
agent $i \ne r$ at the time of her choice, we have
\[
v_i(Z_i)\ge v_i(P_j)\ge d_i(P_j).
\]
As the bundles $Z_i$ are pairwise disjoint and none of them intersects $P_j$, we conclude that $P_j \in \mathcal{D}_r$, which contradicts the assumption that $P_j \notin \mathcal{D}_r$.\qed\par
\end{samepage}

\par\addvspace{7pt}
\begin{samepage}
\noindent\textbf{\refstepcounter{claim}\label{clm:remainder}Claim~\theclaim.} \textit{We have} $R \in \mathcal{D}_r$\textit{.}\par\nobreak
\vspace{3pt}
\noindent\textit{Proof of Claim~\ref{clm:remainder}.} Suppose that $R \notin \mathcal{D}_r$ and let $C \subseteq R$ be an inclusion-wise minimal set such that $C \notin \mathcal{D}_r$. Since
$\emptyset \in \mathcal{D}_r$, $C$ is nonempty. By the minimality of $C$, for every good $g \in C$ we have $C \setminus \{g\} \in \mathcal{D}_r$.
Furthermore, no good in $C$ was chosen by any agent. Therefore, for every $i \ne r$, all the bundles
$C \setminus \{g\}$, $g \in C$, were available to $i$ when she chose $Z_i$. This implies that
\[
v_i(Z_i)\ge\max_{g\in C}v_i(C\setminus\{g\})=d_i(C).
\]
Hence, the bundles $Z_i$ certify that $C \in \mathcal{D}_r$, which contradicts the choice of $C$.\qed\par
\end{samepage}

\par\addvspace{7pt}
By Claim~\ref{clm:chosen}, exactly $p$ of the $n - 1$ agents choose previously allocated bundles. The remaining
$n-1-p$ agents choose bundles in $\mathcal{D}_r$ from the unallocated goods. Together with $R$, which belongs
to $\mathcal{D}_r$ by Claim~\ref{clm:remainder}, these bundles form the desired partition.
\renewcommand{\qedsymbol}{\ensuremath{\blacksquare}}
\end{proof}

Note that in Claim~\ref{clm:remainder}, the certificates for the different sets $C\setminus\{g\}$ may have nothing in common.
We only use the feasibility of these sets to make them available to the agents. The choices of the
agents themselves provide a single certificate for $C$.

\subsection{The Allocation Algorithm and Its Analysis}
We now explain how to maintain the assumption of Lemma~\ref{lem:partition} throughout the algorithm. Let $A$
be the set of unassigned agents and suppose that we have partitioned the unallocated goods into
$|A|$ bundles, each of which is \reefx{}-feasible for some fixed agent $r \in A$. If we allocate one of
these bundles to $r$, we may violate the assumption of Lemma~\ref{lem:partition} for another agent in $A$. To avoid
this, we use the following matching lemma of Akrami and Rathi \cite[Lemma 3.3]{ref4}. We include the
proof for completeness.

\begin{lemma}\label{lem:matching} Let $G=(L,A,E)$ be a bipartite graph with $|L| = |A| \ge 1$ such that some vertex in
$A$ is adjacent to all the vertices in $L$. There exists a nonempty set $S \subseteq L$ such that the subgraph
induced by $S$ and its neighborhood $\Gamma (S)$ admits a perfect matching.
\end{lemma}

\begin{proof} Let $S$ be a nonempty subset of $L$ of minimum cardinality satisfying $|\Gamma (S)| \le |S|$. Such a
set exists since $L$ itself satisfies the inequality. If $|S| = 1$, the common neighbor guarantees that
$|\Gamma (S)| = 1$. Otherwise, for any $\ell \in S$, by the minimality of $S$ we have
\[
|S|-1<|\Gamma(S\setminus\{\ell\})|\le|\Gamma(S)|\le|S|.
\]
Thus $|\Gamma (S)| = |S|$. Moreover, for every nonempty proper subset $T$ of $S$, we have $|\Gamma (T)| > |T |$.
The lemma follows from Hall's theorem \cite{ref9}.
\end{proof}

For each $r \in N$, we can construct $\mathcal{D}_r$ by enumerating the $n^m$ allocations of $M$. Whenever an
allocation $Y$ satisfies $v_i(Y_i) \ge d_i(Y_r)$ for all $i \ne r$, we add $Y_r$ to $\mathcal{D}_r$ and store one such certificate
$Y(r, Y_r)$. This step takes exponential time in general. Our algorithm establishes the existence of
\reefx{} allocations.

\begin{center}\begin{minipage}{\linewidth}\small
\hrule\vspace{4pt}
\textbf{\refstepcounter{algorithm}\label{alg:allocation}Algorithm~\thealgorithm.} Finding a complete \reefx{} allocation\par\vspace{2pt}\hrule\vspace{1.8em}
\noindent Compute $\mathcal{D}_i$ and store a certificate $Y(i, B)$ for every $i \in N$ and $B \in \mathcal{D}_i$.\par
\noindent $A \gets N$.\par
\noindent \textbf{while} $A \ne \emptyset$ \textbf{do}\par
\noindent \hspace*{1.4em}Choose an arbitrary agent $r \in A$ and let $P_1, \ldots , P_p$ be the bundles already allocated.\par
\noindent \hspace*{1.4em}Let $\langle B_1, \ldots , B_{|A|}\rangle$ be the partition returned by Algorithm~\ref{alg:partition} for $r$.\par
\noindent \hspace*{1.4em}Construct $G=(L,A,E)$ with $L = \{1, \ldots , |A|\}$ and $(\ell,i)\in E$ iff $B_\ell \in \mathcal{D}_i$.\par
\noindent \hspace*{1.4em}Choose a smallest nonempty $S \subseteq L$ with $|\Gamma (S)| \le |S|$.\par
\noindent \hspace*{1.4em}Find a perfect matching between $S$ and $\Gamma (S)$.\par
\noindent \hspace*{1.4em}\textbf{for} each matched pair ($\ell , j$) \textbf{do}\par
\noindent \hspace*{2.8em}$X_j \gets B_\ell$ and $Y^j \gets Y(j, B_\ell )$.\par
\noindent \hspace*{1.4em}$A \gets A \setminus\Gamma (S)$.\par
\noindent \textbf{return} $X$ and $(Y^j)_{j\in N}$.\par
\vspace{1.1em}\hrule
\end{minipage}\end{center}

\begin{proof}[Proof of Theorem~\ref{thm:existence}] We show that at the beginning of each iteration of Algorithm~\ref{alg:allocation}, for every
$j \notin A$,
\begin{equation}\label{eq:invariant}
X_j\in\mathcal{D}_j \qquad\text{and}\qquad X_j\notin\mathcal{D}_i\qquad\text{for all } i\in A.
\end{equation}
Clearly, \eqref{eq:invariant} holds initially since $A = N$. Suppose that it holds at the beginning of an iteration and
let $r$ be the agent chosen in this iteration. Since all the $n - |A|$ allocated bundles are outside $\mathcal{D}_r$,
by Lemma~\ref{lem:partition} we can partition the unallocated goods into $|A|$ bundles in $\mathcal{D}_r$. Thus, $r$ is adjacent
to every vertex in $L$. Note that we have a separate vertex for each position in the partition, even
if several bundles are empty.

By Lemma~\ref{lem:matching}, we can match all the vertices in $S$ to all the agents in $\Gamma (S)$. For every matched
pair ($\ell , j$), the definition of $G$ implies that $B_\ell \in \mathcal{D}_j$. Furthermore, for every $i \in A\setminus\Gamma (S)$ and every
$\ell \in S$, we have $B_\ell \notin \mathcal{D}_i$, since otherwise $i$ would belong to $\Gamma (S)$. Together with the induction
hypothesis for the previously allocated bundles, this proves~\eqref{eq:invariant} for the next iteration.

Every iteration allocates a bundle to at least one agent. In the last iteration, $\Gamma (S) = A$ and
hence $|S| = |A|$. Therefore, all the remaining goods are allocated. By~\eqref{eq:invariant}, every agent $j$ receives
a bundle in $\mathcal{D}_j$, and the corresponding allocation $Y^j$ is a reverse certificate for $j$ in the original
instance.
\end{proof}

\section{On the Relation Between \eefx{} and \reefx{}}\label{sec:certificates}
By Theorem~\ref{thm:existence} and the result of Akrami and Rathi \cite{ref4}, we can always guarantee \eefx{} and
\reefx{} separately. In this section, we consider allocations that satisfy both properties.

\subsection{Common Certificates}
Let $X$ be an allocation that is both \eefx{} and \reefx{}. For every agent $r$, we have two allocations
$F^r$ and $Y^r$, both of which allocate $X_r$ to $r$. We say that $r$ has a \textit{common certificate} if we can
choose $F^r = Y^r$. In other words, in this allocation $r$ does not strongly envy any other agent and
no other agent strongly envies $r$.

One may wonder how much we gain over \efx{} by allowing a different common certificate for
each agent. This question is particularly interesting for three agents. In this case, out of the six
\efx{} inequalities, four should hold in the common certificate for any given agent. The only two
inequalities that may fail are those between the other two agents.

\vspace{-4pt}
\begin{proposition}\label{prop:common} There exists an instance with three agents and monotone valuation functions
that admits no \efx{} allocation, yet admits a complete allocation with a common certificate for
every agent.
\end{proposition}

\begin{proof} Consider the instance of Akrami et al. \cite[Section 3.1, equations (2)--(3)]{ref3}. We briefly
describe the valuation functions for completeness. There are three agents $a, b, c$ of types $A, B, C$,
respectively, and eight goods $A_1, A_2, B_1, B_2, C_1, C_2, x, y$. For an agent of type $T$, let $U$ and $V$
denote the two other types. The value of a nonempty bundle is the maximum of one and the
values of all the patterns in the following table that it contains. The empty bundle has value zero.

\begin{center}\vspace{-3pt}
\begin{tabular}{lcccccc}
\toprule
Pattern & $UV x$ & $T y$ & $UV$ & $T x$ & $Uy, V y$ & $T U, T V$ \\
\midrule
Value & 7 & 6 & 5 & 4 & 3 & 2 \\
\bottomrule
\end{tabular}\vspace{-3pt}
\end{center}
For instance, a bundle containing $B_1, C_2$, and $x$ has value seven to agent $a$. In what follows, we
use juxtaposition to denote a set of goods.

Akrami et al. \cite{ref3} show that this instance does not admit an \efx{} allocation. Consider the
allocation
\[
X=\langle B_1C_1x,A_1A_2C_2,B_2y\rangle.
\]
Agent $c$ values her bundle at three, whereas removing $B_1$ from the bundle of $a$ leaves $C_1x$, which
is worth four to $c$. This is the only violation of \efx{} in $X$. Consequently, $X$ itself is a common
certificate for $b$.

\begin{center}
\begin{tabular}{ccccc}
\toprule
Fixed agent & Bundle of $a$ & Bundle of $b$ & Bundle of $c$ & Only violation \\
\midrule
$a$ & $\fixedbundle{B_1C_1x}$ & $A_1C_2y$ & $A_2B_2$ & $c \to b$ $(5 < 6)$ \\
$b$ & $B_1C_1x$ & $\fixedbundle{A_1A_2C_2}$ & $B_2y$ & $c \to a$ $(3 < 4)$ \\
$c$ & $A_1A_2C_1C_2$ & $B_1x$ & $\fixedbundle{B_2y}$ & $b \to a$ $(4 < 5)$ \\
\bottomrule
\end{tabular}
\end{center}
Here $i \to j$ means that $i$ strongly envies $j$. To obtain a common certificate for $a$, we exchange
$A_2$ and $y$ between $b$ and $c$. Agent $c$ now receives a bundle of value five and strongly envies only
$b$. Similarly, to obtain a common certificate for $c$, we keep $B_2y$ fixed and allocate $B_1x$ to $b$ and
the remaining goods to $a$. The only agent who strongly envies another agent is $b$, who strongly
envies $a$. Thus, in each row, all four inequalities involving the agent whose bundle is fixed are
satisfied.
\end{proof}

\subsection{Separate and Common Certificates}
In the proof of Proposition~\ref{prop:common}, we were free to choose the allocation $X$. Now suppose that we
are given an allocation that is both \eefx{} and \reefx{}. Even for the instance in Proposition~\ref{prop:common},
whether every agent admits a common certificate depends on the particular allocation.

\begin{proposition}\label{prop:separate} An allocation that is both \eefx{} and \reefx{} may not admit a common certificate
for every agent, even when there are only three agents.
\end{proposition}

\begin{proof} Consider the following allocation of the same eight goods.
\[
X'=\langle A_1A_2B_1,B_2y,C_1C_2x\rangle.
\]
The values of the agents for their own bundles are $2,6$, and 4, respectively. The maximum deletion
values they face are $1,2$, and 5, respectively. The only violation is $c \to a$. Therefore, $X'$ is a
forward certificate for $a$, a common certificate for $b$, and a reverse certificate for $c$. The other two
certificates are given below.

\begin{center}
\begin{tabular}{lccc}
\toprule
 & Bundle of $a$ & Bundle of $b$ & Bundle of $c$ \\
\midrule
Reverse certificate for $a$ & $\fixedbundle{A_1A_2B_1}$ & $B_2C_1x$ & $C_2y$ \\
Forward certificate for $c$ & $A_1A_2y$ & $B_1B_2$ & $\fixedbundle{C_1C_2x}$ \\
\bottomrule
\end{tabular}
\end{center}
In the first row, $b$ and $c$ receive bundles of values four and six, respectively, whereas $d_b(X_a') = 2$
and $d_c(X_a') = 5$. In the second row, $c$ receives a bundle of value four and the two deletion values
for her are three and one. Hence, $X'$ is both \eefx{} and \reefx{}.

We show that every forward certificate for $a$ partitions the remaining goods into $C_1C_2x$ and
$B_2y$, up to a permutation. Since there are five remaining goods, one of the two bundles, say $B$,
contains at least three goods. Every pair of goods in $B$ has value at most two to $a$, as otherwise
removing a good outside this pair would leave a bundle of value more than $v_a(X_a') = 2$.

If $y \in B$, then $B$ contains at least one of $B_2, C_1, C_2$ in addition to $y$, giving a pair of value
three to $a$. Thus $y \notin B$. Moreover, $B$ cannot contain both $B_2$ and a good of type $C$, since such a
pair has value five to $a$. Consequently, $B = C_1C_2x$ and the other bundle is $B_2y$.

Agent $c$ values either of these bundles at most four. However, after removing $A_1$ from $X_a'$,
the remaining bundle $A_2B_1$ has value five to $c$. Thus, in every forward certificate for $a$, agent $c$
strongly envies $a$.
\end{proof}

\section{Conclusion and Open Problems}
In this paper, we showed that for any number of agents with monotone valuation functions, a
complete \reefx{} allocation always exists. Together with the result of Akrami and Rathi \cite{ref4}, this
establishes the existence of each of the two epistemic guarantees separately.

Perhaps the most interesting question is whether there always exists an allocation that is both
\eefx{} and \reefx{}. A natural approach is to require every bundle chosen from the unallocated
goods in Algorithm~\ref{alg:partition} to admit both certificates for $r$. However, even the empty bundle, which is
always \reefx{}-feasible, may not admit a forward certificate. Consider, for instance, two agents
and two goods of value one to each agent.

A stronger question is whether there always exists an allocation that admits a common certificate for every agent. Proposition~\ref{prop:separate} shows that even if we find an allocation satisfying both
guarantees, we may have to change the allocation to obtain common certificates. Proposition~\ref{prop:common}
shows that this is possible on the same instance despite the nonexistence of an \efx{} allocation.

From an algorithmic point of view, it would be interesting to find a polynomial-time algorithm
for computing a \reefx{} allocation together with its certificates, even for explicitly given additive
valuations. Our construction uses the families $\mathcal{D}_r$ both to partition the unallocated goods and to
construct the bipartite graph in Algorithm~\ref{alg:allocation}.

Finally, we ask whether \reefx{} and \efone{} can always be guaranteed simultaneously
in the actual allocation for monotone valuations. For additive valuations, Akrami et al. \cite{ref2} guarantee \eefx{} together with \efl{}, which
implies \efone{}. In the reverse direction, the bundle that an agent receives in the certificate for one
agent may be entirely different from the one she receives in the certificate for another agent. For
\efone{}, her actual bundle should suffice for all these comparisons.

\paragraph{Disclosure.} The research ideas, the formulation of \reefx{}, and the proof strategy
for the main result are due to the authors. OpenAI's ChatGPT was used to assist with the
formalization and verification of individual proof steps and the preparation of the manuscript.
The authors take full responsibility for the content of the paper.


\clearpage
\begin{thebibliography}{99}
\raggedright

\bibitem{ref1} Elad Aigner-Horev and Erel Segal-Halevi. Envy-free matchings in bipartite graphs and their
applications to fair division. Information Sciences, 587:164--187, 2022. \doiLink{10.1016/j.ins.2021.11.059}.

\bibitem{ref2} Hannaneh Akrami, Uriel Feige, Ryoga Mahara, Kurt Mehlhorn, and Nidhi Rathi. The pow\-er of share-based notions in proving envy-based fairness guarantees. Preprint, 2026. \arxivLink{2602.11732v2}.

\bibitem{ref3} Hannaneh Akrami, Simon Mackenzie, Alexander Mayorov, Kurt Mehlhorn, Shreyas Srinivas, Mashbat Suzuki, and Christoph Weidenbach. \efx{} need not exist. Preprint, 2026. \arxivLink{2604.18216v4}.

\bibitem{ref4} Hannaneh Akrami and Nidhi Rathi. Epistemic \efx{} allocations exist for monotone valuations.
Proceedings of the AAAI Conference on Artificial Intelligence, 39(13):13520--13528, 2025.
\doiLink{10.1609/aaai.v39i13.33476}. Extended version, \arxivLink{2405.14463v2}. Lemma numbers
refer to the extended version.

\bibitem{ref5} Haris Aziz, Sylvain Bouveret, Ioannis Caragiannis, Ira Giagkousi, and J\'er\^ome Lang. Knowledge, fairness, and social constraints. In Proceedings of the Thirty-Second AAAI Conference
on Artificial Intelligence, pages 4638--4645, 2018. \doiLink{10.1609/aaai.v32i1.11590}.

\bibitem{azizMackenzie2016} Haris Aziz and Simon Mackenzie. A discrete and bounded envy-free cake cutting protocol for any number of agents. Preprint, 2016. \arxivLink{1604.03655}.

\bibitem{ref6} Ioannis Caragiannis, Jugal Garg, Nidhi Rathi, Eklavya Sharma, and Giovanna Varricchio. New fairness concepts for allocating indivisible items. In Proceedings of the Thirty-Second International Joint Conference on Artificial Intelligence, pages 2554--2562, 2023.
\doiLink{10.24963/ijcai.2023/284}.

\bibitem{ref7} Ioannis Caragiannis, David Kurokawa, Herv\'e Moulin, Ariel D. Procaccia, Nisarg Shah, and
Junxing Wang. The unreasonable fairness of maximum Nash welfare. ACM Transactions on
Economics and Computation, 7(3), Article 12, 2019. \doiLink{10.1145/3355902}.

\bibitem{chaudhuryThree} Bhaskar Ray Chaudhury, Jugal Garg, and Kurt Mehlhorn. \efx{} exists for three agents. Preprint, 2020. \arxivLink{2002.05119}.

\bibitem{ref8} Bhaskar Ray Chaudhury, Telikepalli Kavitha, Kurt Mehlhorn, and Alkmini Sgouritsa. A
little charity guarantees almost envy-freeness. SIAM Journal on Computing, 50(4):1336--1358, 2021. \doiLink{10.1137/20M1359134}.

\bibitem{cohenEPMMS} Saar Cohen, Nicholas Teh, Paul W. Goldberg, and Michael J. Wooldridge.
Epistemic pairwise maximin share: Four agents and beyond. Preprint, 2026.
\arxivLink{2612.28336}.

\bibitem{cuiThreshold} Guanyu Cui, Zihe Wang, and Zhewei Wei. The exact threshold for \efx{}
with monotone valuations. Preprint, 2026.
\arxivLink{2612.20620}.

\bibitem{feldmanEPMMS} Michal Feldman, Amos Fiat, Yael Nissan, and Tomasz Ponitka.
Epistemic pairwise maximin share. Preprint, 2026.
\arxivLink{2606.18921}.

\bibitem{ref9} Philip Hall. On representatives of subsets. Journal of the London Mathematical Society,
s1-10(1):26--30, 1935. \doiLink{10.1112/jlms/s1-10.37.26}.

\bibitem{hosseiniOrdinal} Hadi Hosseini, Andrew Searns, and Erel Segal-Halevi.
Ordinal maximin share approximation for goods. Journal of Artificial Intelligence Research,
74:353--391, 2022. \doiLink{10.1613/jair.1.13317}.

\bibitem{hosseiniWithholding} Hadi Hosseini, Sujoy Sikdar, Rohit Vaish, Hejun Wang, and Lirong Xia.
Fair division through information withholding. Proceedings of the AAAI Conference on Artificial
Intelligence, 34(2):2014--2021, 2020. \doiLink{10.1609/aaai.v34i02.5573}.

\bibitem{ref10} Richard J. Lipton, Evangelos Markakis, Elchanan Mossel, and Amin Saberi. On approximately fair allocations of indivisible goods. In Proceedings of the 5th ACM Conference on
Electronic Commerce, pages 125--131, 2004. \doiLink{10.1145/988772.988792}.

\bibitem{maharaEFX} Ryoga Mahara. Extension of additive valuations to general valuations on the
existence of \efx{}. In 29th Annual European Symposium on Algorithms (ESA 2021), LIPIcs,
volume 204, pages 66:1--66:15, 2021. \doiLink{10.4230/LIPIcs.ESA.2021.66}.

\bibitem{ref11} Benjamin Plaut and Tim Roughgarden. Almost envy-freeness with general valuations. SIAM
Journal on Discrete Mathematics, 34(2):1039--1068, 2020. \doiLink{10.1137/19M124397X}.
\end{thebibliography}
\end{document}